# FireForge: a visual, node-based toolbox for deploying online MRI reconstruction and processing pipelines

Zain Aboobacker[a,b*], Ruimin Feng[a,b*], Wei-Ching Lo[a,b], Kelvin Chow[c], Bryan Clifford[d], and Fang Liu[a,b]

[a] Athinoula A. Martinos Center for Biomedical Imaging, Massachusetts General Hospital, Charlestown, Massachusetts, United States

[b] Harvard Medical School, Boston, Massachusetts, United States

[c]Siemens Healthcare Ltd., Calgary, Canada

[d]Siemens Medical Solutions USA, Inc., Malvern, Pennsylvania, United States

*Zain Aboobacker and Ruimin Feng contributed equally to this work

Running title: FireForge: visual MRI pipelines for online deployment

Corresponding author: Fang Liu, Ph.D.<br>
Athinoula A. Martinos Center for Biomedical Imaging<br>
149 13th Street, Suite 2301<br>
Charlestown, Massachusetts 02129<br>
United States

Phone: 1-617-643-4887

Fax: 1-617-726-7422

Email: fliu12@mgh.harvard.edu

# ABSTRACT

This work aimed to develop a visual, node-based framework that makes MRI algorithms easy to use and deploy online through reproducible, shareable pipelines. Algorithms are packaged as reusable nodes with typed inputs, outputs, and configurable parameters. Users assemble nodes into workflows in a visual editor. Graph validation and automated code generation then convert each workflow into a Python module. Each module follows the same execution path offline in ModuleSimu and online through Siemens FIRE, allowing direct deployment after offline validation. GRAPPA, compressed sensing, and two deep learning reconstructions were evaluated offline on retrospectively undersampled brain FLAIR data ($R = 4$) and online on prospectively undersampled T2-weighted brain data ($R = 3–4$) on a 3T Prisma scanner. Online deployment was further demonstrated with two multi-step workflows. The first combined reconstruction with knee cartilage segmentation by FATE-SAM, a training-free few-shot adaptation of SAM2. The second performed quantitative susceptibility mapping (QSM) on 3D GRE brain data. All four reconstruction workflows were compiled into executable modules and ran end-to-end offline. When deployed online, the four workflows reconstructed prospectively undersampled brain images and returned them to the scanner console. The multi-step workflows also ran end-to-end online, from raw k-space data to knee cartilage contours and whole-brain susceptibility maps on the console. By combining reusable nodes, automated code generation, and a shared offline-online execution path, FireForge provides a visual framework for translating MRI algorithms from offline research to scanner-integrated workflows.

# 1 INTRODUCTION

Magnetic resonance imaging (MRI) has benefited substantially from advances in computational imaging and artificial intelligence. A broad range of algorithms have been developed across the MRI workflow, including image reconstruction, quantitative mapping, segmentation, disease classification, and computer-aided diagnosis.[1,2] These methods have demonstrated considerable potential to improve acquisition efficiency, image quality, quantitative assessment, and clinical decision-making. However, translating methodological advances into user-friendly and deployable tools remains a persistent challenge.[3,4]

A major contributor to this challenge is the fragmented landscape of MRI research algorithms, in which many methods are developed and implemented in stand-alone, custom codebases and evaluated primarily in offline settings. Using or combining these methods often requires users to understand and modify method-specific code, which creates barriers to adoption, particularly for researchers who are new to the field or working outside their area of expertise. Online deployment further requires integration of the resulting processing workflows with the scanner’s reconstruction system. Multiple vendor interfaces support this integration, including the Siemens Framework for Image Reconstruction Environments (FIRE)[5] research application, the Open Recon feature in Siemens syngo MR XA60,[6] and Philips Recon2.0 platform.[7] Both Siemens interfaces utilize the open-source ISMRM Raw Data (MRD) format as a communications standard.[8] Even with these interfaces, developers must adapt each workflow to receive raw data from the scanner, coordinate processing, and return images to the console. Several open-source tools have helped address these challenges. Gadgetron[9] provides a high-performance, C++-based modular framework for real-time MRI reconstruction and analysis using the MRD format, although its complexity can present challenges for novice users. The Graphical Programming Interface (GPI)[10] offers a Python-based visual programming environment for prototyping MRI methods, with examples primarily focused on non-Cartesian reconstruction and a custom data interface. An end-to-end open-source acquisition and reconstruction workflow combining Pulseq and BART has demonstrated online reconstruction through FIRE.[11] The BART toolbox is a powerful reconstruction framework for many accelerated reconstructions but similarly has a steep learning curve due to its C framework.[12] The python-ismrmrd-server repository offers a Python reference implementation of the MRD communication framework but does not inherently provide modularity within individual processing workflows.[13] In this work, we developed FireForge, a visual, node-based framework for constructing and deploying MRI processing workflows. FireForge provides a library of reusable nodes for fundamental MRI operations and allows complex, user-defined algorithms, including deep learning methods, to be encapsulated as custom nodes through a standardized interface. Users visually assemble these nodes into pipelines, which FireForge validates and compiles into readable Python processing modules. The generated modules run through the same MRD-based interface offline and online. A workflow can be tested and debugged on recorded data, with intermediate outputs inspected at each node, and then deployed through Siemens FIRE for scanner-integrated processing without modification. We demonstrate FireForge with conventional and deep learning MRI reconstruction and processing workflows evaluated offline and online.

# 2 METHODS

## 2.1 Overview

FireForge is a modular toolbox for building MRI processing workflows through a graphical interface (**Figure 1**). By automating code generation and handling MRD input and output, FireForge allows users to focus on algorithm design while facilitating code reuse and modularity. Users select node-based processing operations and connect their inputs and outputs to define the flow of data. FireForge validates the resulting graph and compiles it into a Python processing module. The same module can be tested offline on previously acquired MRI data or deployed online through Siemens FIRE to process data from the scanner and return the results to the console. FireForge is written in Python (version 3.12 or later) and uses Dear PyGui (version 2.0.0) for its graphical interface.

## 2.2 Reusable node library

The node library is the foundation on which all FireForge workflows are built (Figure 1A). Each node encapsulates a single processing operation through a common interface that declares typed inputs and outputs, configurable parameters, and an operation binding specifying the Python function to be called and how the node’s inputs, parameters, and outputs map to that function. Node interfaces are defined through a Python application programming interface (API) that allows developers to distinguish between required and optional input ports. **Supporting Information S1** presents the GRAPPA node definition as an example of how developers use the Python API to define a node and map the inputs, outputs, and configurable parameters to the underlying reconstruction function. Once defined, these ports and parameters are exposed to users through the graphical interface (e.g., **Figures 3A-D**). The graphical editor, validator, and compiler interact with nodes only through this interface, so new methods can be added to the library without modifying the rest of the framework. The library contains three kinds of nodes: built-in operations, custom algorithms, and reusable subgraphs.

Built-in nodes cover basic MRI operations, such as Fourier transforms, k-space and coil processing, coil sensitivity estimation,[14] and components for GRAPPA,[15] SENSE,[16] and compressed-sensing reconstruction.[17] In their current form, these reconstruction nodes wrap existing implementations from BART[12] and the pygrappa package.[18]

Custom algorithm nodes integrate more advanced, method-specific research code, such as deep learning-based reconstruction and post-processing methods. To add a custom method, developers wrap an existing Python function by defining its node interface and registering the node, adapting data formats as needed. Depending on the method and level of modularity required, an algorithm can be encapsulated into a single node or divided into multiple nodes.

Groups of connected nodes can also be packaged as subgraphs, which appear in the editor as a single node. The inputs and outputs of a subgraph are defined by dedicated boundary nodes, which become the ports of the subgraph node. FireForge compiles each subgraph into a callable Python function, allowing it to be reused in other workflows like any other node. A multistage algorithm can therefore be represented either as individual operations or as a single reusable component. Subgraphs can be nested to organize complex methods hierarchically, with each level exposing only the inputs and outputs required by the level above. Each subgraph can also be tested independently to facilitate debugging and validation.

## 2.3 Visual workflow assembly

Workflows are constructed in the graphical editor by selecting nodes from the node library and connecting them (**Figure 1B**). Nodes are added from a searchable palette organized by function, and their parameters are configured directly on each node. Users then link nodes by connecting the output port of one node to the input port of the next. Data flows from an input node, which receives the acquired data, to an output node, which returns the results. Different types of nodes, including built-in, custom, and subgraph nodes, can be combined within the same graph. Each graph is saved as a JSON project file that records its nodes, parameter values, connections, and layout, so a workflow can be reloaded, revised, or shared with users who have the required engines and dependencies. An example JSON project file describing the GRAPPA reconstruction workflow, including its node definitions, parameter values, connections, and graphical layout, is provided in **Supporting Information S2**.

## 2.4 Graph validation and code generation

Once a workflow has been assembled, FireForge validates its graph and compiles it into an executable Python processing module (**Figure 1C**). This process consists of four stages.

First, FireForge checks the structure of the graph. Each workflow must contain a valid input node and output node, with every required input connected to a port of a compatible type. FireForge also flags nodes that are left unconnected and input ports that receive more than one connection. A topological sort then orders the nodes so that each runs only after the nodes it depends on. Cycles, for which no valid order exists, are reported as errors. These checks cover only the structure of the workflow. Data-dependent requirements, such as array dimensions or algorithm-specific constraints, are checked by each processing function at runtime.

Second, the compiler traverses the validated graph in execution order and translates each node’s operation binding into Python statements using Python’s ast module[19] to construct an abstract syntax tree (AST). Each connected output is assigned a variable, which is passed as an argument to downstream operations. Configured parameter values are embedded directly in the generated function calls.

Third, these statements are inserted into a runtime template that provides the entry point of the processing module and handles data exchange in the MRD format. The template receives incoming acquisitions, organizes them into the inputs expected by the workflow, such as k-space data, sampling masks, and acquisition headers, and returns the workflow outputs, such as reconstructed images or segmentation results, as MRD images. The completed module is written out as readable Python source, so the processing sequence can be inspected independently of the graphical editor. As an example, **Supporting Information S3** provides the Python processing module generated from the GRAPPA workflow, illustrating how the compiler translates node connections and configured parameters into executable function calls within the MRD runtime template.

Finally, when debugging is enabled, the compiler inserts capture calls after each node operation. Intermediate outputs are named by node and port, linking each result directly to the visual graph. Together with the compilation logs, these captures allow users to identify the step at which an unexpected result first appears.

## 2.5 Execution and inspection

Compiled modules are executed through an open-source MRD server implementation (python-ismrmrd-server),[13] which is shared by offline testing and online deployment (**Figure 1D**). For each session, the server receives a processing configuration and the MRD XML header, then imports the selected Python module and invokes the processing entry point provided by its runtime template.

For offline testing, ModuleSimu runs a compiled module on a recorded MRD dataset without scanner access. A local client streams the recorded data to a server running the module and saves the returned results. Because this exchange uses the same MRD interface as the scanner, the test covers data input and output as well as the processing itself. Users can inspect the generated code, final results, intermediate outputs, and execution logs within FireForge. If a result is unexpected, users can adjust a node parameter or connection, recompile the module, and repeat the test, forming the refinement loop shown in **Figure 1**.

For online deployment, the same module is hosted by an MRD server connected to Siemens FIRE. During acquisition, the scanner-side FIRE interface streams the raw data in MRD format to the server, which runs the module and returns the results to the scanner, where they are displayed on the console. No changes to the module are required between offline testing and online deployment.

## 2.6 Experimental setup

We evaluated four reconstruction methods implemented as FireForge workflows: GRAPPA,[15] wavelet-based compressed sensing,[17] and two scan-specific deep learning methods implemented as custom nodes: ZS-SSL[20] and MAX[21]. ZS-SSL trains a physics-guided unrolled network using the undersampled data from the scan being reconstructed. MAX learns subject-specific anatomical representations shared across contrasts to accelerate multi-contrast MRI. For offline evaluation, each workflow was run with ModuleSimu on brain FLAIR data retrospectively undersampled at an acceleration factor of $R = 4$. The compressed sensing node ran BART’s parallel imaging and compressed sensing (PICS) solver with the alternating direction method of multipliers (wavelet weight = 0.001, total variation weight = 0, maximum 100 iterations). The node did not specify a separate convergence tolerance. For online evaluation, the same workflows were deployed through FIRE on a 3T MAGNETOM Prisma scanner (Siemens Healthineers, Forchheim, Germany) to demonstrate deployment feasibility. Prospectively undersampled T2-weighted brain images were reconstructed from two healthy volunteers, with $R = 3$ for GRAPPA and compressed sensing and $R = 4$ for ZS-SSL and MAX.

Two additional workflows were deployed on the same scanner to demonstrate multi-step processing beyond reconstruction. For the first workflow, we acquired sagittal T2-weighted fat-suppressed knee images from one healthy volunteer using a 2D turbo spin-echo sequence (TR/TE = 5000/62 ms, FOV = $140 \times 140$ $mm^2$, matrix = $192 \times 320$, 30 slices, slice thickness = 4.0 mm, slice gap = 0.4 mm). We reconstructed individual coil images by 2D inverse Fourier transform and combined them using the root sum of squares. A custom node segmented the knee cartilage using FATE-SAM,[22] which adapts SAM2[23] to 3D medical image segmentation using a few annotated support images without additional training. The second workflow performed QSM[24] on fully sampled multi-echo 3D GRE brain data acquired from one healthy volunteer with a 32-channel head coil (TR = 30 ms; four echoes, TE = 8.18–20.0 ms, $\Delta TE$ = 3.94 ms; voxel size = $1.72 \times 1.72 \times 2.0$ $mm^3$; FOV = $220 \times 220 \times 160$ $mm^3$; matrix = $128 \times 128 \times 80$). Coil images were reconstructed and combined using MCPC-3D-S,[25] followed by Laplacian-based phase unwrapping,[26,27] V-SHARP background field removal,[28] and susceptibility estimation with STAR-QSM.[29] Echo times and acquisition geometry were read directly from the MRD XML and acquisition headers. Phase processing and dipole inversion were executed on the GPU.

All in vivo studies were approved by the institutional review board, with written informed consent obtained from the participants.

# 3 RESULTS

## 3.1 Graphical interface

The FireForge interface is shown in **Figure 2A**, with enlarged views of its five main regions provided in **Figure 2B**. These regions include a menu bar for file management, validation, code generation, server launch, and debugging; a searchable node library; a visual node editor; graph and subgraph managers; and a console for logs and commands. Generated modules were tested on recorded data through the ModuleSimu dialog (**Figure 2C**) and hosted for online deployment in the ISMRMRD Server window (**Figure 2D**).

## 3.2 Offline reconstruction

**Figure 3A-D** shows the FireForge workflows for GRAPPA, compressed sensing, ZS-SSL, and MAX. All four workflows were compiled into executable Python modules and ran end-to-end in ModuleSimu, producing brain FLAIR reconstructions from data retrospectively undersampled at $R = 4$. The workflows shared input and output nodes. The GRAPPA and compressed sensing workflows were assembled from built-in nodes, whereas ZS-SSL and MAX were integrated as custom nodes. **Figure 3E** shows the reconstruction results for each method, along with matched enlargements and absolute difference maps relative to the fully sampled reference. The absolute difference maps are displayed with fivefold amplification.

**Figure 4** details the MAX workflow. The parent graph contains three subgraphs: acquisition setup, prior training, and reconstruction. Acquisition setup removes readout oversampling, selects calibration k-space, estimates ESPIRiT coil sensitivities, and derives a tissue mask. Prior training loads the MPRAGE reference image from a file path specified as a node parameter and uses it together with the tissue mask to generate augmented images and train the subject-specific prior. For offline testing, a previously recorded MPRAGE image is used, whereas during online deployment, the MPRAGE image acquired in the same scan session is sent to the specified file path via the FIRE interface. Reconstruction fits an implicit neural representation to the undersampled k-space and refines it with an unrolled network combining MPRAGE-guided CNN regularization and data consistency. Each subgraph compiles to a separate Python function, allowing individual stages to be inspected and reused.

## 3.3 Online image reconstruction with the Siemens FIRE research application

**Figure 5** shows the online reconstruction setup and results on the 3T Prisma scanner, including the FIRE configuration on the scanner (**Figure 5A**), the protocols **(Figure 5B**), a server-log excerpt (**Figure 5C**), and the reconstructed images displayed on the scanner console (**Figure**

**5D**). During acquisition, FIRE streamed the prospectively undersampled T2-weighted brain data to the four reconstruction modules, which ran on an MRD server hosted on an external computer. Each module reconstructed the data and returned the images directly to the scanner console for display. The server log documented the scanner connection, data transfer, module execution, and image return.

## 3.4 Online cartilage segmentation

**Figure 6** shows the knee reconstruction and segmentation workflow on the 3T Prisma scanner. During acquisition, FIRE streamed the T2-weighted fat-suppressed knee data to the compiled module. The module first reconstructed the images and then passed them directly to the FATE-SAM node, which used the annotated support images to segment the cartilage. The scanner console displayed the reconstructed images with white cartilage contours (yellow arrows in **Figure 6**). The process ran automatically after acquisition, without manual data export or user interaction.

## 3.5 Online quantitative susceptibility mapping

**Figure 7** shows the QSM workflow (**Figure 7C**), server log (**Figure 7B**), and susceptibility maps displayed on the scanner console (**Figure 7A**). The module extracted acquisition geometry from the MRD header, combined 32 coils across four echoes, and generated a brain mask. STAR-QSM converged after five iterations. The maps were returned to the scanner 13 s after the geometry was logged and displayed alongside the standard images. Processing ran automatically after acquisition.

# 4 DISCUSSION

We developed FireForge, a visual, node-based toolbox that assembles MRI processing workflows from reusable nodes and compiles them into Python modules that can be run offline or on the scanner through Siemens FIRE. Our experiments show that conventional reconstruction, deep learning-based reconstruction, image segmentation, and QSM can be expressed through the same node interface and executed with the same runtime infrastructure.

A central design choice of FireForge is the separation of algorithm implementation from workflow construction and scanner integration. Existing methods are wrapped as nodes, while the runtime template handles data reception and result return. Researchers can therefore combine methods developed by others or replace a single processing stage without studying method-specific code or writing scanner communication logic. This lowers the barrier to adopting new methods, particularly for users working outside their area of expertise. Subgraphs extend this separation to multistage methods: the MAX workflow exposes three subgraphs at the top level, while each stage remains available for inspection and reuse (**Figure 4**).

FireForge also narrows the gap between offline development and online deployment. Because ModuleSimu runs a module through the same MRD interface used on the scanner, problems with data ingestion and output formatting can be identified before scanner time is used. In addition, generated modules are written as readable Python source (**Supporting Information S3**), workflows are stored as JSON project files (**Supporting Information S2**), and debug captures record the output of each node. Together, these features make each processing step traceable, supporting reproducibility, documentation, and institutional or regulatory review.

The node interface extends beyond reconstruction, as illustrated by the segmentation and QSM workflows. The same interface could accommodate other tasks such as motion correction, image quality assessment, disease detection and classification, and computer-aided diagnosis. Given a structured description of each node’s interface, large language models could generate wrappers for existing code without reimplementing each method.

This work has several limitations. First, the current node library covers a limited set of MRI methods. Because new algorithms can be added through lightweight node wrappers, the library is designed to grow with contributions from the research community. Second, shared projects depend on external engines, model weights, and software environments, which could be addressed through containerization. Third, we evaluated knee cartilage segmentation only after Fourier reconstruction. Whether iterative or learned reconstruction improves segmentation remains unknown. Finally, FireForge currently supports online deployment through Siemens FIRE. Future work will extend support to other scanner platforms.

# 5 CONCLUSIONS

FireForge provides a visual, node-based framework for building MRI processing workflows and deploying them on the scanner through Siemens FIRE. By encapsulating existing algorithms as reusable nodes, generating readable Python modules, and testing these modules offline through the same interface used online, FireForge is designed to reduce the effort required to translate MRI methods from offline research to scanner-integrated applications. Our experiments show that the same framework can support online reconstruction, segmentation, and quantitative mapping, suggesting the potential of FireForge for a broad range of MRI processing tasks.

# 6 ACKNOWLEDGEMENTS

The research reported in this publication was supported by the National Institute of Biomedical Imaging and Bioengineering under Award Number R21EB031185, and the National Institute of Arthritis and Musculoskeletal and Skin Diseases under Award Numbers R01AR081344, R01AR079442, and R56AR081017.

# 7 Data Availability Statement

FireForge is open-source and publicly available at https://github.com/I3Tlab/FireForge. The source code and workflow configurations are provided in the same repository to facilitate reproducibility. End-to-end offline examples are included and can be executed without scanner access, whereas online deployment requires a Siemens MRI scanner equipped with the FIRE interface. The authors commit to maintaining the software for at least five years following publication. Post-publication support will be provided through the public GitHub repository, where users can report bugs and request new features via GitHub Issues, access software updates via GitHub Releases, and consult the documentation for installation and workflow development.

# 9 Figure Captions

**Figure 1.** FireForge overview. (A) Built-in operations, custom algorithms, and subgraphs are encapsulated as reusable nodes. (B) Nodes are connected and configured in a visual editor, and the workflow is saved as a JSON file. (C) Validation and code generation produce a readable Python module. (D) The module runs offline with ModuleSimu on recorded MRD data or online on the scanner through Siemens FIRE. Final results, intermediate node outputs, and logs support iterative refinement.

**Figure 2.** (A) The main interface of FireForge is organized into five annotated regions, including (1) the menu bar for file management, validation, code generation, server launch, and debugging, (2) the searchable node library, (3) the visual node editor, (4) the graph and subgraph managers, and (5) the console for logs and commands. (B) Zoomed-in views of the five regions in (A), with corresponding numbers. The yellow and blue boxes highlight the ModuleSimu and Run ISMRMRD Server commands, respectively, which open the windows shown in (C) and (D). (C) The ModuleSimu dialog runs a generated module on recorded MRD data for offline testing. (D) The ISMRMRD Server window hosts the module for online deployment through Siemens FIRE.

**Figure 3.** Offline reconstructions using ModuleSimu. (A–D) FireForge workflows for (A) GRAPPA, (B) compressed sensing, (C) ZS-SSL, and (D) MAX, built from shared input/output nodes and method-specific reconstruction nodes. In panels A and B, green and red title bars identify input and output nodes, respectively. Purple marks calibration nodes and brown marks reconstruction nodes. (E) Magnitude images of the fully sampled reference and the four reconstructions of brain FLAIR data retrospectively undersampled at $R = 4$. Cyan boxes mark the same $80 \times 80$-pixel region in the fully sampled reference and each reconstruction. The middle row shows this region at $3\times$ magnification. The bottom row shows absolute differences from the reference, calculated from the magnitude images before windowing and displayed with fivefold amplification for qualitative comparison.

**Figure 4.** MAX workflow organized as nested subgraphs. (A) Parent graph; (B) acquisition setup; (C) prior training; (D) reconstruction. Each subgraph compiles into a separate Python function. Acquisition setup (B) removes readout oversampling, selects calibration k-space, estimates ESPIRiT coil sensitivities, and derives a tissue mask. Prior training (C) uses the MPRAGE reference image and the tissue mask to generate augmented images and train the subject-specific prior. Reconstruction (D) fits an implicit neural representation to undersampled k-space and refines

it with an unrolled network combining MPRAGE-guided CNN regularization and data consistency.

**Figure 5.** Online MRI reconstruction with the Siemens FIRE research application. (A) Scanner configuration routes raw data through FIRE. (B) FireForge-generated modules reconstruct prospectively undersampled data using GRAPPA and compressed sensing ($R = 3$) or MAX and ZS-SSL ($R = 4$). (C) The numbered log entries mark (1) scanner connection and raw data transfer, (2) the start of the reconstruction module, and (3) image return to the scanner. (D) T2-weighted brain images are reconstructed online by four methods and displayed on the scanner console. Identifying information was redacted (black boxes).

**Figure 6.** Online knee cartilage segmentation with the Siemens FIRE research application. The workflow combines inverse Fourier transformation, root-sum-of-squares coil combination, and FATE-SAM segmentation. The log shows the scanner connection, module launch, and image return. Yellow arrows indicate the white cartilage contours on the T2-weighted fat-suppressed images displayed on the scanner console. Identifying information was redacted (black boxes).

**Figure 7.** Online QSM with the Siemens FIRE research application. (A) Susceptibility maps displayed on the scanner console. (B) The server log records acquisition geometry, coil combination, mask refinement, STAR-QSM convergence after five iterations, and return of the maps. (C) FireForge workflow consisting of acquisition setup, total field estimation, brain masking, and dipole inversion. Identifying information was redacted (black boxes).

**Supporting Information S1.** Python definition of the GRAPPA node, including input and output ports, configurable parameters, and operation binding to the underlying reconstruction function.

**Supporting Information S2.** JSON representation of the GRAPPA workflow, including node definitions, parameters, graphical coordinates, and port connections.

**Supporting Information S3.** Python module generated from the workflow in Supporting Information S2. Duplicate imports were consolidated and long statements reformatted for readability; the processing calls and parameters were retained.

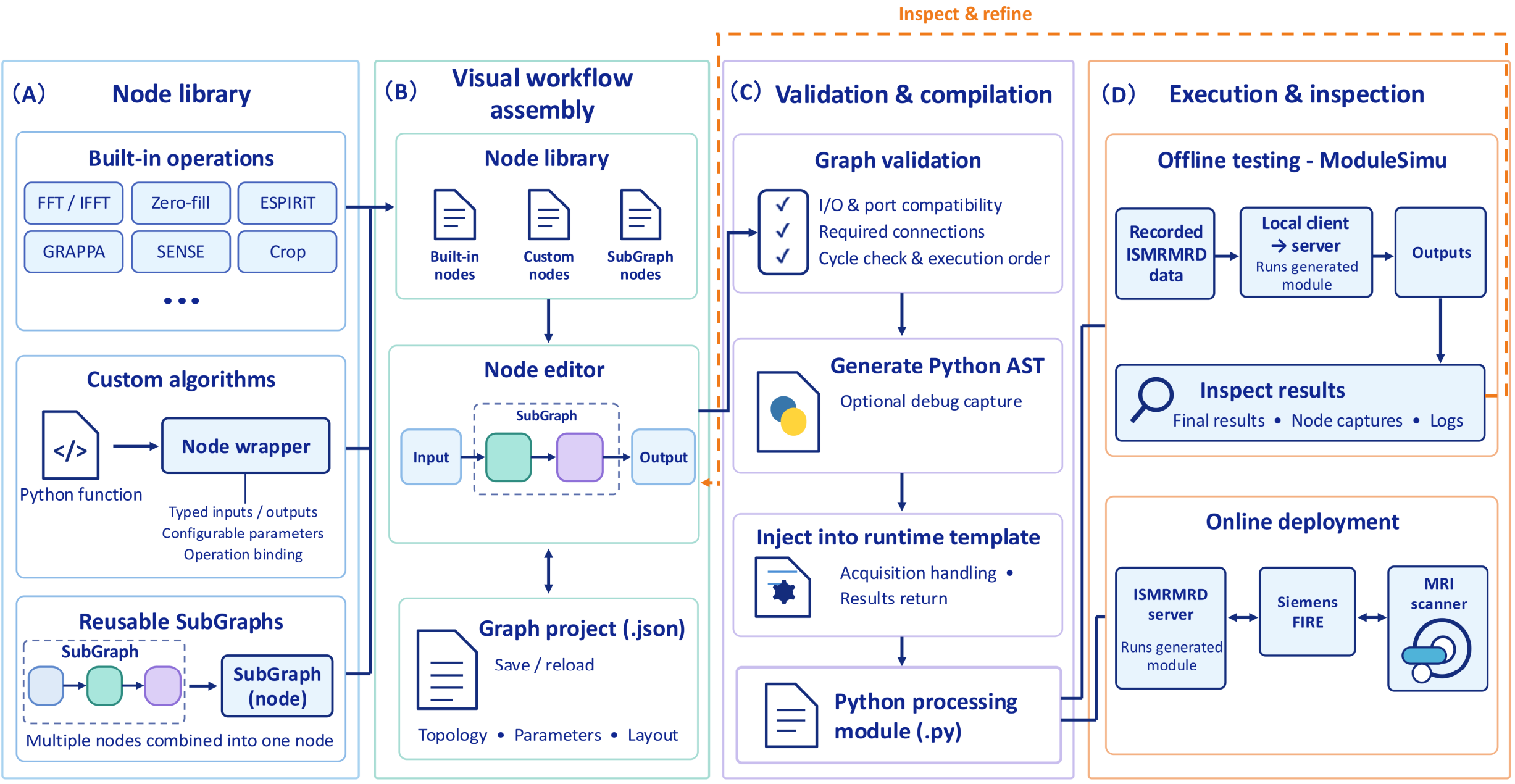

**Figure 1.** FireForge overview. (A) Built-in operations, custom algorithms, and subgraphs are encapsulated as reusable nodes. (B) Nodes are connected and configured in a visual editor, and the workflow is saved as a JSON file. (C) Validation and code generation produce a readable Python module. (D) The module runs offline with ModuleSimu on recorded ISMRMRD data or online on the scanner through Siemens FIRE. Final results, intermediate node outputs, and logs support iterative refinement.

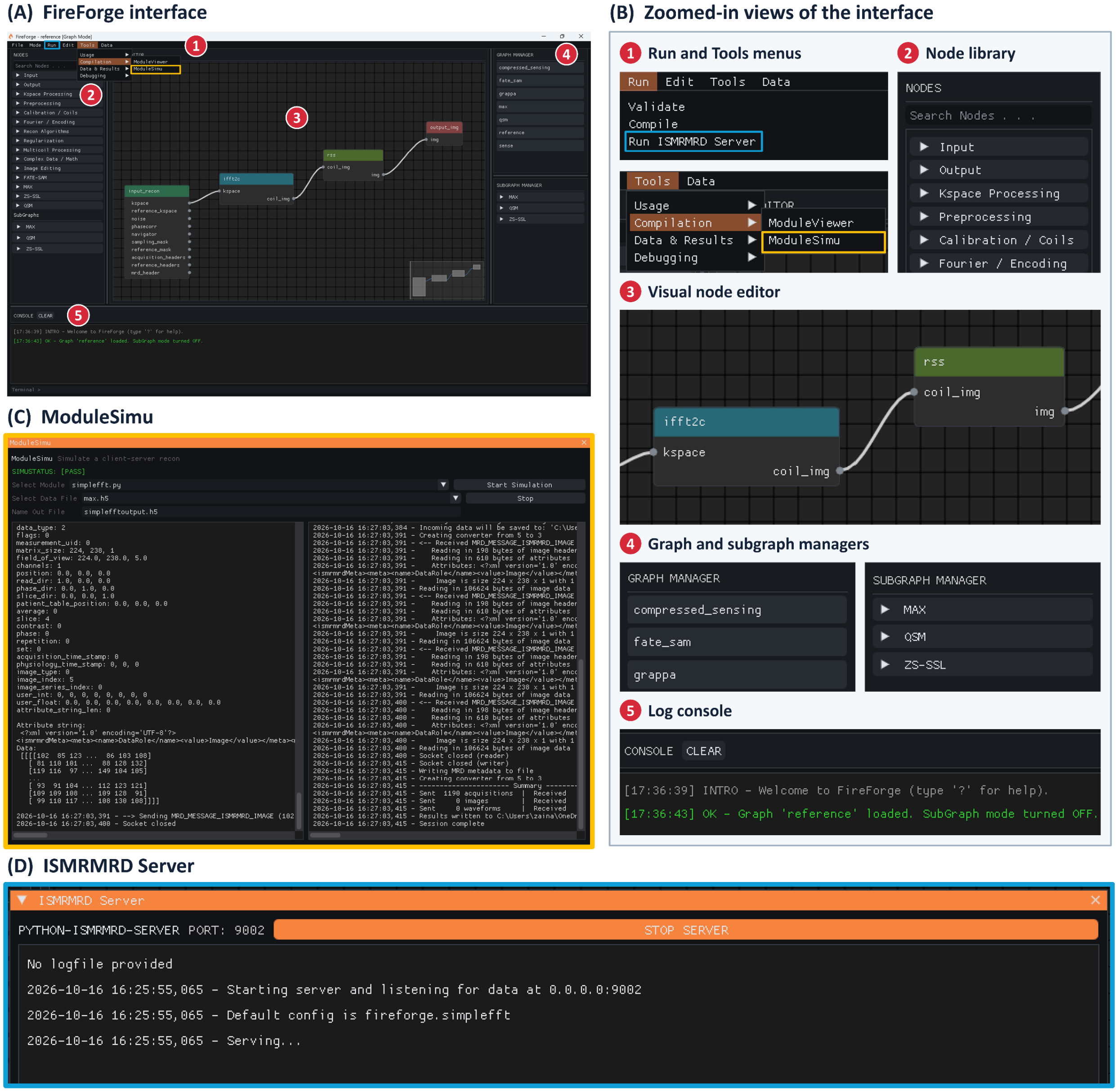

**Figure 2.** (A) The main interface of FireForge is organized into five annotated regions, including (1) the menu bar for file management, validation, code generation, server launch, and debugging, (2) the searchable node library, (3) the visual node editor, (4) the graph and subgraph managers, and (5) the console for logs and commands. (B) Zoomed-in views of the five regions in (A), with corresponding numbers. The yellow and blue boxes highlight the ModuleSimu and Run ISMRMRD Server commands, respectively, which open the windows shown in (C) and (D). (C) The ModuleSimu dialog runs a generated module on recorded ISMRMRD data for offline testing. (D) The ISMRMRD server window hosts the module for online deployment through Siemens FIRE.

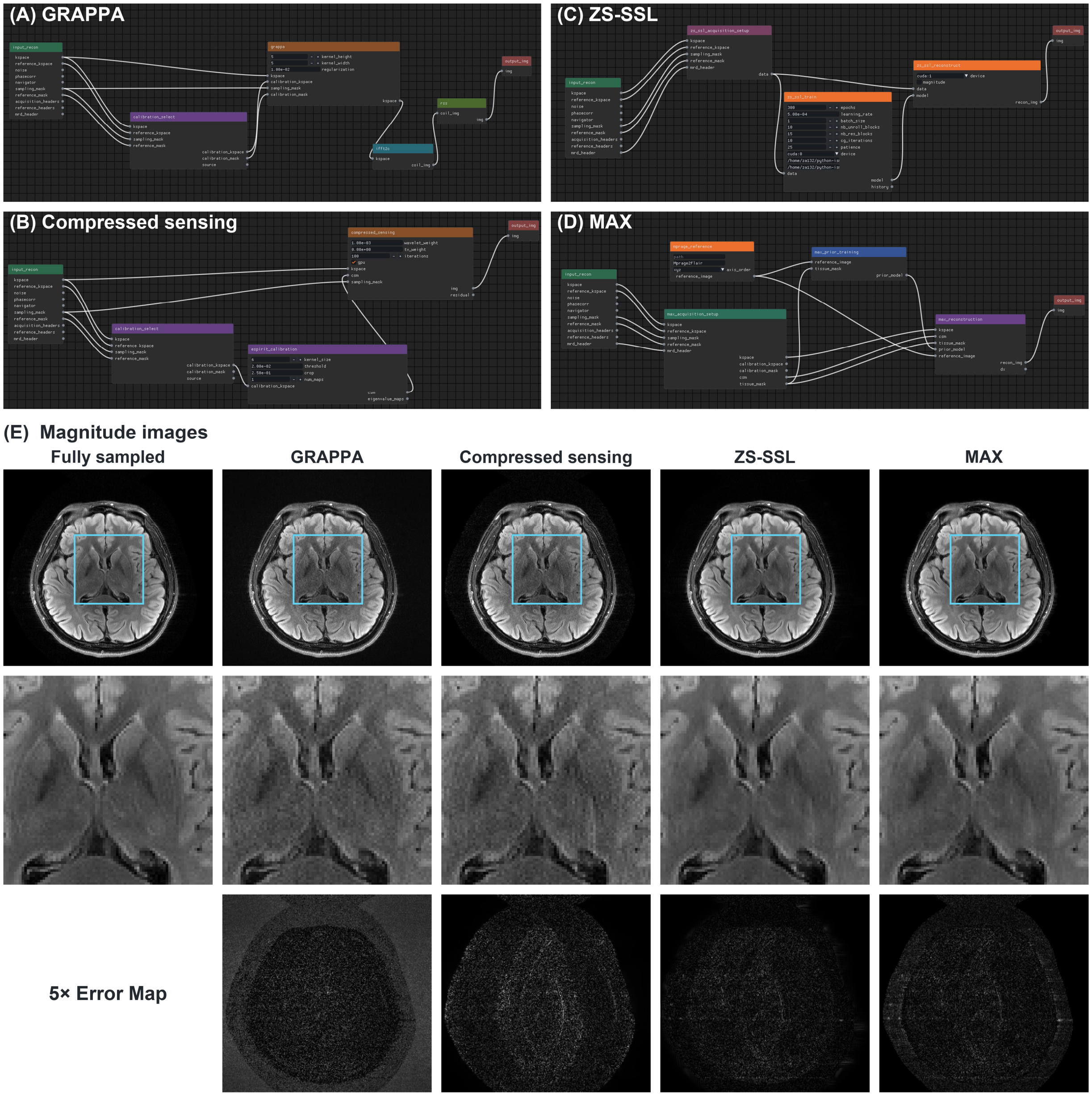

**Figure 3.** Offline reconstructions using ModuleSimu. (A–D) FireForge workflows for (A) GRAPPA, (B) compressed sensing, (C) ZS-SSL, and (D) MAX, built from shared input/output nodes and method-specific reconstruction nodes. In panels A and B, green and red title bars identify input and output nodes, respectively. Purple marks calibration nodes and brown marks reconstruction nodes. (E) Magnitude images of the fully sampled reference and the four reconstructions of brain FLAIR data retrospectively undersampled at $R = 4$. Cyan boxes mark the same $80 \times 80$-pixel region in the fully sampled reference and each reconstruction. The middle row shows this region at $3\times$ magnification. The bottom row shows absolute differences from the reference, calculated from the magnitude images before windowing and displayed with fivefold amplification for qualitative comparison.

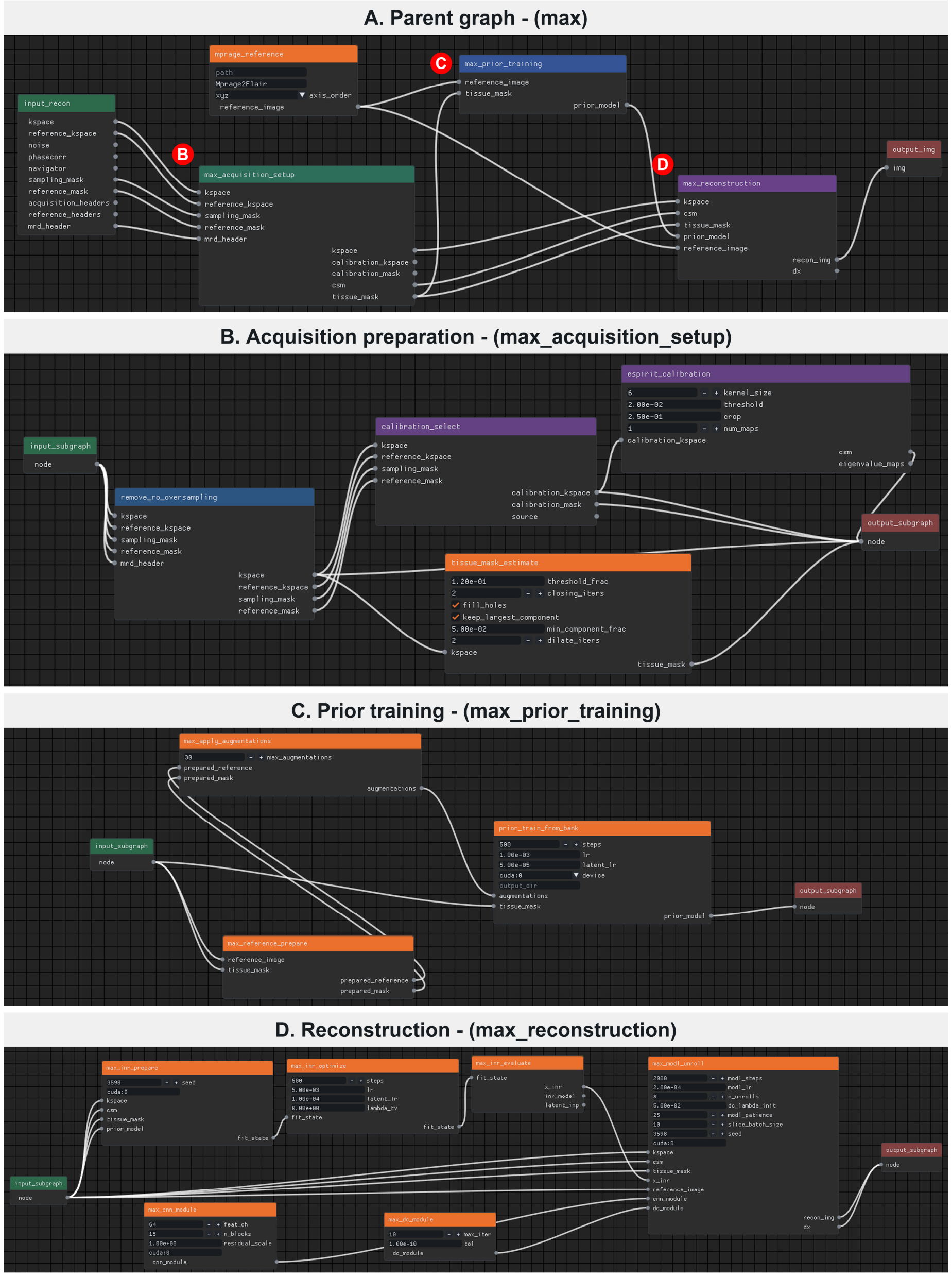

**Figure 4.** MAX workflow organized as nested subgraphs. (A) Parent graph; (B) acquisition setup; (C) prior training; (D) reconstruction. Each subgraph compiles into a separate Python function. Acquisition setup (B) removes readout oversampling, selects calibration k-space, estimates ESPIRiT coil sensitivities, and derives a tissue mask. Prior training (C) loads the MPRAGE reference image from a file path specified as a node parameter and uses it with the tissue mask to generate augmented images and train the subject-specific prior. Reconstruction (D) fits an implicit neural representation to undersampled k-space and refines it with an unrolled network combining MPRAGE-guided CNN regularization and data consistency.

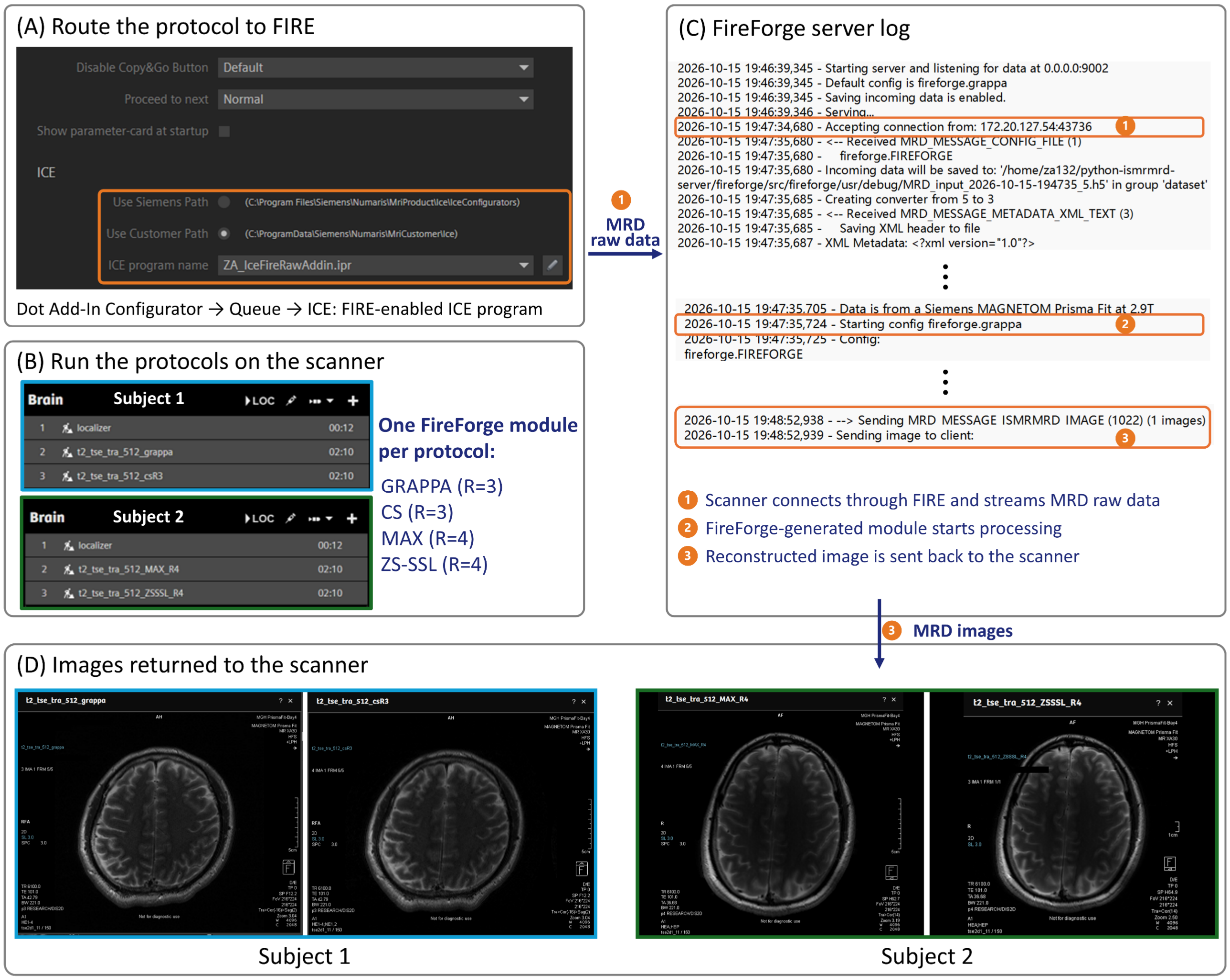

**Figure 5.** Online MRI reconstruction with the Siemens FIRE research application. (A) Scanner configuration routes raw data through FIRE. (B) FireForge-generated modules reconstruct prospectively undersampled data using GRAPPA and compressed sensing ($R = 3$) or MAX and ZS-SSL ($R = 4$). (C) The numbered log entries mark (1) scanner connection and raw data transfer, (2) the start of the reconstruction module, and (3) image return to the scanner. (D) T2-weighted brain images are reconstructed online by four methods and displayed on the scanner console. Identifying information was redacted (black boxes).

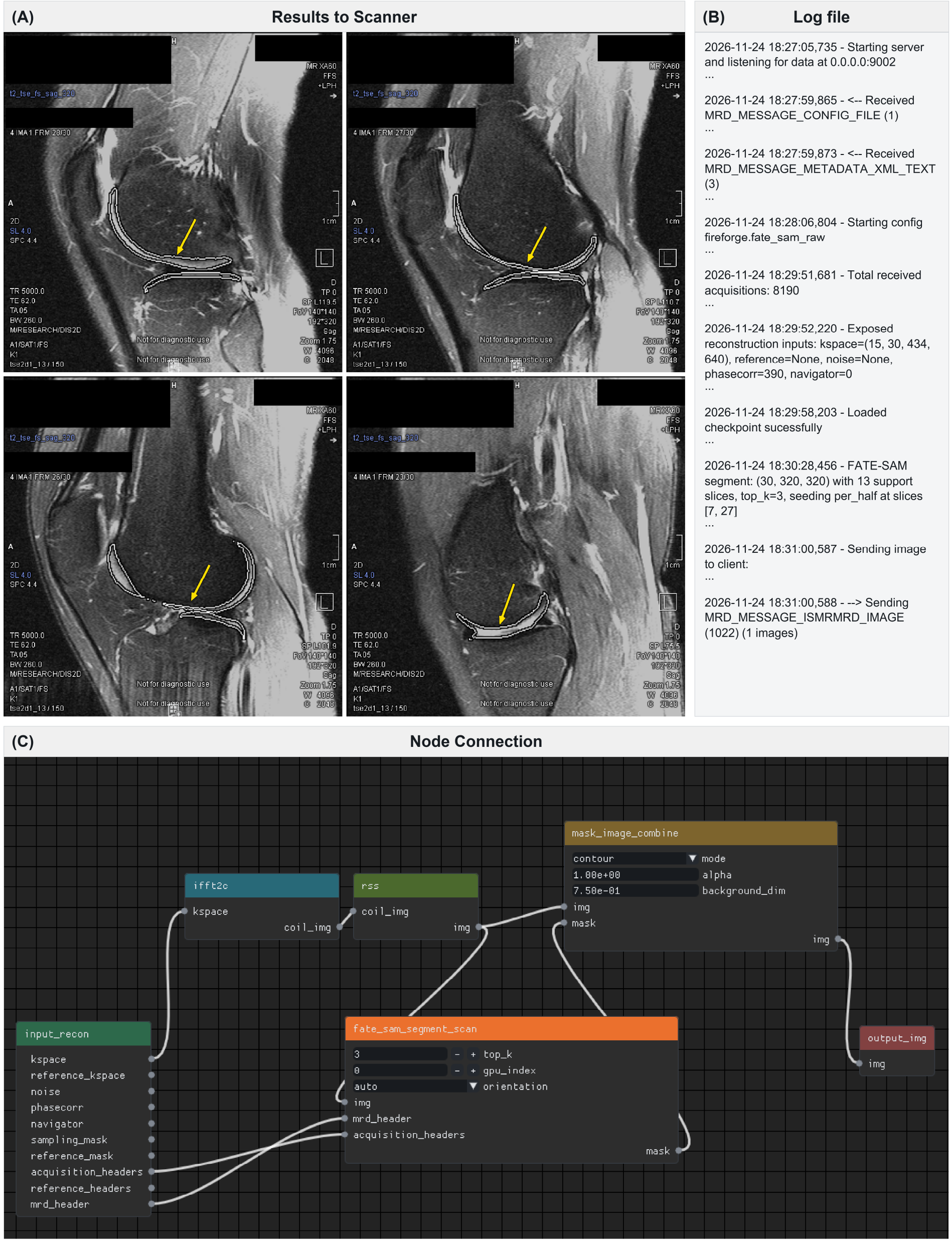

**Figure 6.** Online knee cartilage segmentation with the Siemens FIRE research application. The workflow combines inverse Fourier transformation, root-sum-of-squares coil combination, and FATE-SAM segmentation. The log shows the scanner connection, module launch, and image return. Yellow arrows indicate the white cartilage contours on the T2-weighted fat-suppressed images displayed on the scanner console. Identifying information was redacted (black boxes).

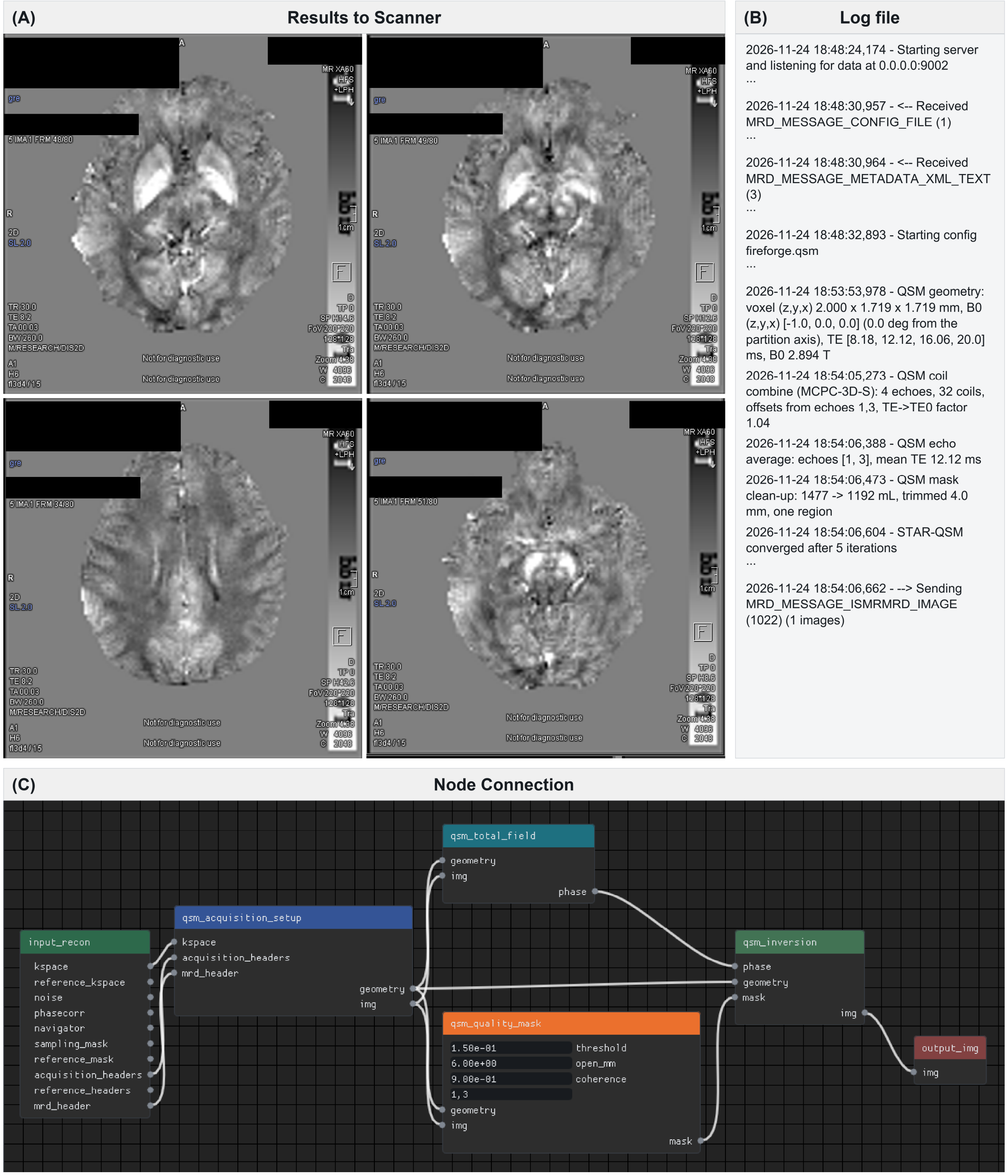

**Figure 7.** Online QSM with the Siemens FIRE research application. (A) Susceptibility maps displayed on the scanner console. (B) The server log records acquisition geometry, coil combination, mask refinement, STAR-QSM convergence after five iterations, and return of the maps. (C) FireForge workflow consisting of acquisition setup, total field estimation, brain masking, and dipole inversion. Identifying information was redacted (black boxes).

# FireForge: a visual, node-based toolbox for deploying online MRI reconstruction and processing pipelines

## Supporting Information S1. GRAPPA node definition

Python definition of the GRAPPA node, including input and output ports, configurable parameters, and operation binding to the underlying reconstruction function.

```
class GRAPPA(Node):
    NAME = "grappa"
    INPUTS = PortMap(
        Port('kspace', KSPACE),
        Port('calibration_kspace', KSPACE),
        Port('sampling_mask', SAMPLE_MASK),
        Port('calibration_mask', SAMPLE_MASK),
    )
    OUTPUTS = PortMap(
        Port('kspace', KSPACE),
    )
    PARAMS = ParamMap(
        Field('kernel_height', 'int', default=5),
        Field('kernel_width', 'int', default=5),
        Field('regulari22zation', 'float', default=0.01),
    )

    OPERATION = FireForgeOperation(
        spec='fireforge.nodelib.engine.reconstruction:grappa_recon',
        args=(
            Input(name='kspace'),
            Input(name='calibration_kspace'),
            Input(name='sampling_mask'),
            Input(name='calibration_mask'),
        ),
        kwargs={
            'kernel_height': Param(name='kernel_height'),
            'kernel_width': Param(name='kernel_width'),
            'regularization': Param(name='regularization'),
        },
        targets=(
            Output(name='kspace'),
        ),
    )
```

# Supporting Information S2. GRAPPA workflow project file

JSON representation of the GRAPPA workflow, including node definitions, parameters, graphical coordinates, and port connections.

```
{
  "metadata": {
    "projname": "grappa",
    "projtype": "fireforge.graph",
    "fireforge.version": "1.0.0"
  },
  "nodes": {
    "node_1": {"type": "input_recon", "params": {}},
    "node_2": {
      "type": "grappa",
      "params": {"kernel_height": 5, "kernel_width": 5, "regularization": 0.01}
    },
    "node_3": {"type": "calibration_select", "params": {}},
    "node_5": {"type": "ifft2c", "params": {}},
    "node_6": {"type": "rss", "params": {}},
    "node_7": {"type": "output_img", "params": {}}
  },
  "node_pos": {
    "node_1": [-496.0, -466.0],
    "node_2": [204.0, -446.0],
    "node_3": [-42.0, -172.0],
    "node_5": [622.0, -132.0],
    "node_6": [854.0, -84.0],
    "node_7": [826.0, -377.0]
  },
  "connections": [
    ["node_1", "kspace", "node_3", "kspace"],
    ["node_1", "reference_kspace", "node_3", "reference_kspace"],
    ["node_1", "sampling_mask", "node_3", "sampling_mask"],
    ["node_1", "reference_mask", "node_3", "reference_mask"],
    ["node_3", "calibration_kspace", "node_2", "calibration_kspace"],
    ["node_1", "kspace", "node_2", "kspace"],
    ["node_3", "calibration_mask", "node_2", "calibration_mask"],
    ["node_1", "sampling_mask", "node_2", "sampling_mask"],
    ["node_5", "coil_img", "node_6", "coil_img"],
    ["node_6", "img", "node_7", "img"],
    ["node_2", "kspace", "node_5", "kspace"]
  ]
}
```

# Supporting Information S3. Generated GRAPPA processing module

Python module generated from the workflow in Supporting Information S2. Duplicate imports were consolidated and long statements reformatted for readability; the processing calls and parameters were retained.

```python
FIREFORGE = True

import logging
import os
import sys
from pathlib import Path

import numpy as np
from fireforge.nodelib.engine.debug import save_debug_value
from fireforge.runtime.volume.assembly import assemble_pipeline_inputs
from fireforge.runtime.volume.classification import classify_acquisitions
from fireforge.runtime.volume.images import format_images
from fireforge.runtime.volume.processing import (
    debug_folder,
    log_pipeline_inputs,
    log_request,
    send_images,
)

debugname = ''
module_name = Path(__file__).stem


def process(connection, config, mrdHeader):
    log_request(config, mrdHeader)
    streams = classify_acquisitions(connection)
    if not streams['imaging']:
        logging.warning('No imaging acquisitions received')
        return
    send_images(connection, process_group(streams, config, mrdHeader))
def process_group(streams, config, mrdHeader):
    pipeline_inputs = assemble_pipeline_inputs(streams, mrdHeader)
    log_pipeline_inputs(streams, pipeline_inputs)
    debugFolder = debug_folder(__file__, debugname)
    data = pipeline_inputs['kspace']

    import fireforge.nodelib.engine.io
    import fireforge.nodelib.engine.reconstruction
    import fireforge.nodelib.engine.multi_coil_processing

    (
        node_1_kspace,
        node_1_reference_kspace,
        node_1_noise,
        node_1_phasecorr,
        node_1_navigator,
        node_1_sampling_mask,
        node_1_reference_mask,
        node_1_acquisition_headers,
        node_1_reference_headers,
        node_1_mrd_header,
```

```
) = fireforge.nodelib.engine.io.reconstruction_inputs(pipeline_inputs)

(
    node_3_calibration_kspace,
    node_3_calibration_mask,
    node_3_source,
) = fireforge.nodelib.engine.reconstruction.calibration_select(
    node_1_kspace,
    node_1_reference_kspace,
    node_1_sampling_mask,
    node_1_reference_mask,
)

node_2_kspace = fireforge.nodelib.engine.reconstruction.grappa_recon(
    node_1_kspace,
    node_3_calibration_kspace,
    node_1_sampling_mask,
    node_3_calibration_mask,
    kernel_height=5,
    kernel_width=5,
    regularization=0.01,
)

node_5_coil_img = fireforge.nodelib.engine.reconstruction.ifft2c(
    node_2_kspace
)
node_6_img = fireforge.nodelib.engine.multi_coil_processing.rss(
    node_5_coil_img
)
data = fireforge.nodelib.engine.io.pass_output(node_6_img)
return format_images(data, streams['imaging'], mrdHeader)
```